\documentclass[letterpaper]{article} 
\usepackage{aaai2027}  
\newif\ifshowcopyright
\showcopyrightfalse
\ifshowcopyright\else\nocopyright\fi

\usepackage[hyphens]{url}  
\usepackage{graphicx} 
\usepackage{natbib}  
\usepackage{caption} 
\usepackage{algorithm}

\usepackage{newfloat}
\usepackage{listings}
\DeclareCaptionStyle{ruled}{labelfont=normalfont,labelsep=colon,strut=off} 
\floatstyle{ruled}
\newfloat{listing}{tb}{lst}{}
\floatname{listing}{Listing}

\usepackage{booktabs}

\usepackage{amsmath,amsfonts}
\usepackage{array}
\usepackage{booktabs} 
\usepackage[caption=false,font=normalsize,labelfont=sf,textfont=sf]{subfig}
\usepackage{textcomp}
\usepackage{url}
\usepackage{verbatim}
\usepackage{graphicx}
\usepackage{cite}
\usepackage[capitalize]{cleveref}
\usepackage{xcolor}

\usepackage{algorithm}
\usepackage[noend]{algpseudocode}
\usepackage{dsfont} 
\providecommand{\href}[2]{#2} 

\usepackage{tikz}
\usetikzlibrary{calc}
\usetikzlibrary{arrows.meta,positioning} 
\usepackage[T1,OT1]{fontenc} 
\newcommand{\heatmapfont}{\fontencoding{T1}\fontfamily{lato-TLF}\fontseries{mb}\selectfont}  
\newcommand{\heatmaplight}{\fontencoding{T1}\fontfamily{lato-TLF}\fontseries{l}\selectfont}  
\newcommand{\spidertitlefont}{\fontencoding{T1}\fontfamily{lato-TLF}\fontseries{sb}\selectfont}  
\newif\ifheatmapcorr
\heatmapcorrtrue

\newlength{\rotH} 
\newlength{\colW} 

\usepackage{csquotes}  
\usepackage{pifont}
\newcommand{\cmark}{\ding{51}}%

\DeclareRobustCommand{\omark}{\tikz[baseline=-0.6ex]\draw[line width=0.6pt] (0,0) circle (0.6ex);}
\DeclareRobustCommand{\fmark}{\tikz[baseline=-0.6ex]\fill (0,0) circle (0.6ex);}

\def\p{\ensuremath{\mathbf{p}}}

\def\s{\ensuremath{\mathbf{s}}}

\def\x{\ensuremath{\mathbf{x}}}

\def\RR{\ensuremath{\mathbb{R}}}

\def\bdelta{\ensuremath{\boldsymbol{\delta}}}
\def\btheta{\ensuremath{\boldsymbol{\theta}}}

\newcommand{\papertitle}{MOSmaxxing: On the Pitfalls of Optimizing Predicted Speech Quality Scores}

\newcommand{\paperabstract}{%
Neural network-based mean opinion score (MOS) predictors are increasingly used not only to evaluate speech processing systems but also as training objectives. In this work, we investigate whether optimizing predicted MOS improves perceived speech quality or merely raises the predicted values. We first study the vulnerability of nine MOS predictors using test-time adversarial attacks. We show that perturbations constrained to a minimum local SNR of 40~dB can increase predicted MOS values when targeting one predictor at a time or all nine jointly. Furthermore, attacks on a self-supervised learning (SSL)-based predictor can overoptimize held-out predictors built on the same pretrained SSL checkpoint, raising concerns about their reliability as independent evaluation metrics.
We then fine-tune a target speaker extraction model with an auxiliary loss derived from either one or five MOS predictors. Single-predictor fine-tuning increases predicted MOS values for both optimized and held-out predictors without consistent perceptual gains in human listening tests. Jointly optimizing five predictors likewise raises all five predicted MOS values without statistically significant perceptual improvements. These findings show that higher predicted MOS values, even across multiple predictors, do not necessarily reflect better perceived speech quality, reinforcing the importance of human listening tests when evaluating MOS-optimized speech processing models. 
The attack code and MOS loss functions are available on GitHub\footnote{\href{https://github.com/merlresearch/mosmaxxing}{https://github.com/merlresearch/mosmaxxing}\label{fn:term}}.
} 

\def\BibTeX{{\rm B\kern-.05em{\sc i\kern-.025em b}\kern-.08em
    T\kern-.1667em\lower.7ex\hbox{E}\kern-.125emX}}

\title{\papertitle}
\author{
    Dominik Klement\textsuperscript{\rm{1,2}}\thanks{This work was done during an internship at MERL.}, Yoshiki Masuyama\textsuperscript{\rm{1}}, Christoph Boeddeker\textsuperscript{\rm{1}}, \\ Julius Richter\textsuperscript{\rm{1}}, Kohei Saijo\textsuperscript{\rm{3}}, Gordon Wichern\textsuperscript{\rm{1}}, Jonathan~Le~Roux\textsuperscript{\rm{1}}
}
\affiliations{
    \textsuperscript{\rm 1} Mitsubishi Electric Research Laboratories (MERL), Cambridge, MA, USA \\ \textsuperscript{\rm 2} Speech@FIT, Brno University of Technology, Czechia \enspace
    \textsuperscript{\rm 3} Mitsubishi Electric Corporation, Japan\\
    iklement@fit.vut.cz, \{masuyama, boeddeker, richter, saijo, wichern, leroux\}@merl.com
}

\begin{document}

\maketitle

\begin{abstract}
\paperabstract
\end{abstract}

\section{Introduction}
Speech processing tasks, such as speech enhancement, speech separation, target speaker extraction (TSE), and text-to-speech, aim to produce clean, intelligible, and natural-sounding speech. These systems are often optimized and evaluated using signal-level metrics, such as signal-to-noise ratio (SNR) or scale-invariant signal-to-distortion ratio (SI-SDR) \cite{leroux2019sisdr}, which are not always aligned with human perception. Evaluating perceptual speech quality typically requires human listeners to assign an opinion score on a scale from 1 (bad) to 5 (excellent) to speech samples, which is expensive and time-consuming. To address this limitation, mean opinion score (MOS) predictors based on neural networks have been developed to estimate human ratings automatically \cite{reddy2022dnsmos,saeki_utmos}.
Although speech quality assessment encompasses models beyond MOS prediction, we focus on MOS predictors due to their widespread use in the speech processing community.

Apart from evaluation, MOS predictors are increasingly being used during the optimization of speech processing systems to maximize their predicted MOS. Recent approaches include backpropagating gradients through MOS predictors \cite{close2024hallucination,wang2025improving}, training generative adversarial networks with discriminators that approximate MOS predictions \cite{fu2022metricgan,jiang2025mos}, and reinforcement-learning-based post-training using predicted MOS as rewards \cite{kumar2025using,wang2026flowtts,berdoz2026mos_gspo}. While these approaches aim to improve perceptual quality, optimizing a learned metric does not necessarily improve the underlying property it is intended to measure, also known as Goodhart's law: ``When a measure becomes a target, it ceases to be a good measure'' \cite{strathern1997improving}. In particular, a speech processing model may learn to exploit weaknesses of the MOS predictor, increasing its predicted score without improving the quality perceived by human listeners. This raises two important questions: Does optimizing predicted MOS actually improve perceived speech quality, and can held-out MOS predictors (excluded from the optimization objective) reliably evaluate such improvements? The latter is especially relevant for benchmarks and challenges that use predicted MOS to evaluate systems potentially trained with MOS-based objectives.

Previous studies have demonstrated the vulnerability of speech quality metrics to optimization. \cite{lin2023robustness} showed that adversarial perturbations at an SNR of 30\,dB could significantly increase DNSMOS~\cite{reddy2022dnsmos} predictions with barely perceptible changes in speech quality, while \cite{huang2026attacking_utmos} showed that UTMOS can be manipulated either to decrease predicted quality while preserving the signal or to degrade the signal while preserving its predicted score. \cite{klement2026realtse_report} further demonstrated adversarial optimization of DNSMOS and speaker similarity metrics while preserving word error rate (WER) and voice activity detection (VAD) accuracy.
More recently, \cite{ochiai2026improving_mos} demonstrated simultaneous attacks on four MOS predictors but observed no transfer to an unseen MOS predictor.
Beyond test-time attacks, the PESQetarian \cite{d_Oliveira2024_pesqetarian} demonstrated that optimizing solely for PESQ can yield high scores despite poor perceptual quality, as confirmed by human listening tests.
Furthermore, \cite{de2026perceptual} found that optimizing PESQ during speech enhancement model fine-tuning did not lead to improvements in human-perceived quality.

These findings highlight the risks of metric optimization, but several questions remain.
In particular, the extent to which adversarial optimization transfers between different MOS predictors, and the role of shared training data, model architectures, and pretrained self-supervised learning (SSL) representations in such transfer, are not yet fully understood.
Furthermore, it remains unclear whether optimizing multiple MOS predictors simultaneously can mitigate metric over-optimization, or whether improvements in both optimized and held-out MOS predictors reflect genuine perceptual benefits when these metrics are used as training objectives.

Since neural networks trained with MOS-based objectives could, in principle, exploit vulnerabilities in MOS predictors, we first investigate these vulnerabilities through computationally cheaper test-time optimization. Specifically, we optimize small, per-utterance perturbations designed to be imperceptible while maximizing predicted MOS. We then examine the practical implications of metric optimization through MOS-aware fine-tuning.

\begin{itemize}
    \item \textbf{Vulnerability and transferability of individual MOS predictors.}
    We investigate adversarial attacks on nine MOS predictors using small perturbations constrained to maintain a minimum local SNR of 40\,dB. We demonstrate that each predictor can be substantially over-optimized and examine how these attacks transfer to held-out MOS predictors.
    In contrast to the lack of transfer reported by~\cite{ochiai2026improving_mos},
    we show that attacks can transfer between independently trained
    MOS predictors, particularly when they share the same pretrained SSL checkpoint.

    \item \textbf{Simultaneous optimization of multiple MOS predictors.}
    We show that the predicted scores of all nine MOS predictors can be increased simultaneously using a single constrained perturbation. We further demonstrate this behavior on clean, noisy, and TSE-processed speech, and show that the presence of environmental noise does not prevent score over-optimization.

    \item \textbf{MOS-aware fine-tuning and perceptual quality.}
    We fine-tune a TSE model using auxiliary losses derived from either one or five MOS predictors, considering both real-world recordings and synthetic speech mixtures. We evaluate the resulting models using optimized and held-out MOS predictors, WER, PESQ, and human listening tests. Although scores from both optimized and held-out MOS predictors consistently increase, the listening tests reveal no consistent perceptual benefit. Moreover, higher MOS loss weights tend to worsen PESQ and WER.
\end{itemize}

Overall, our results demonstrate that increases in predicted MOS, even when observed across multiple predictors, do not necessarily correspond to improvements in human-perceived speech quality. They highlight the limitations of relying solely on learned speech quality metrics to evaluate MOS-optimized systems and reinforce the importance of human listening tests for validating perceptual improvements. The attack code and MOS loss functions are available on GitHub\footref{fn:term}.

\section{Metric Optimization}

\begin{figure}[tbp]
    \centering
    \subfloat{\label{fig:finetuning_diagram_attack}}%
    \subfloat{\label{fig:finetuning_diagram_training}}%

\definecolor{jhu_heritage_blue}{RGB}{0,45,114}
\definecolor{jhu_sable}{RGB}{49,38,29}
\definecolor{clsp_red}{RGB}{209,0,23}
\definecolor{lossgreen}{RGB}{27,120,55} 
\begin{tikzpicture}[
	>={Stealth[length=0.5em,width=0.4em]},  
	x=1em, y=1em,
	line width=0.08em,
    wavScale/.style={xscale=0.8},
	wav/.style={line width=0.07em, wavScale},
	font=\footnotesize,
	model/.style={draw=jhu_heritage_blue, fill=jhu_heritage_blue!10, rounded corners=0.15em,
		minimum width=3.8em, minimum height=3em, align=center, font=\bfseries},
	loss/.style={draw=jhu_sable, rounded corners=0.15em, minimum width=8.5em,
		minimum height=1.7em, align=center},
	mydashed/.style={dash pattern=on 0.15em off 0.15em},
	grad/.style={->,  mydashed, draw=clsp_red},
	]
	\begin{scope}[yshift=14.4em]
		\node[anchor=west, font=\bfseries] (titleAtt) at (-2.4,-5.4) {(a) Adversarial attack};
		\begin{scope}[yshift=0em] 

			\node[minimum width=4.4em, wavScale, minimum height=1.55em, anchor=west] (ax) at ($(titleAtt.west) + (0,-2.7em)$) {};
			\draw[black, wav, shift={(ax.center)}]
			plot[domain=-2.2:2.2, samples=120, smooth]
			(\x, {0.6*exp(-0.4*\x*\x)*sin(800*\x)});
			\node[above=-0.18em, text depth=0] at (ax.north) {Input $\x$};

			\node[minimum width=4.4em, wavScale, minimum height=0.65em] (an) at ($(ax) + (0,-3.5)$) {};
			\draw[clsp_red, wav, shift={(an.center)}]
			plot[domain=-2.2:2.2, samples=200, smooth]
			(\x, {0.12*sin(1700*\x) + 0.08*sin(2900*\x + 40)});
			\node[above=-0.18em, text=clsp_red, align=center] (anLabel) at (an.north) {Adversarial\\noise $\btheta$};

			\node[circle, draw, minimum size=1.05em, inner sep=0pt] (mul) at ($(ax-|anLabel.east)!1/2!(an-|anLabel.east) + (0.8,0)$) {};
			\fill (mul.center) circle (0.15em);
			\draw[->] (ax.east) -| (mul.north);
			\draw[->] (an.east) -| (mul.south);
			\node[right, font=\footnotesize] at (an.east -| mul.south) {$\mathbf{1} + d \tanh(\textcolor{clsp_red}{\btheta})$};

			\node[minimum width=4.4em, wavScale, minimum height=1.55em, anchor=west] (aa) at ($(mul.east) + (1.5,0)$) {};
			\draw[wav,shift={(aa.center)}]
			plot[domain=-2.2:2.2, samples=200, smooth]
			(\x, {0.6*exp(-0.4*\x*\x)*sin(800*\x)*(1 + 0.25*sin(1700*\x))});
			\node[above=-0.18em, text depth=0] at (aa.north) {Attacked $\x_{\mathrm{att}}$};
			\draw[->] (mul.east) -- (aa.west);

			\node[loss, right=1.5em of aa, draw=lossgreen, line width=0.11em, minimum height=2.35em] (asqa)
			{$-\frac{1}{K} \sum_{k=1}^{K} \lambda_k\, \mathrm{MOS}_k(\x_{\mathrm{att}})$};
			\draw[->] (aa.east) -- (asqa.west);

			\coordinate (south) at ($(an.south)!1!(asqa.south|-an.south) + (0,-1)$);
			\draw[grad] (asqa.south) |- (south)  node[above left, text=clsp_red] {update $\btheta$} -| (an.south);
		\end{scope}
	\end{scope}

	\begin{scope}[yshift=-9.2em]
		\node[anchor=west, font=\bfseries] (titleFine) at (-2.4,8.8) {(b) MOS-aware fine-tuning};

		\node[minimum width=4.4em, wavScale, minimum height=1.55em, anchor=west] (r) at ($(titleFine -|an.west) + (0,-2.7em)$) {};
		\draw[black, wav, shift={(r.center)}]
		plot[domain=-2.2:2.2, samples=120, smooth]
		(\x, {0.6*exp(-0.4*\x*\x)*sin(700*\x)});
		\node[above=-0.18em, text depth=0] at (r.north) {Reference $\s$};

		\node[model, anchor=north west] (m) at ($(r.south east) + (1.2em, -2.2em)$) {NN};

		\node[minimum width=4.4em, wavScale, minimum height=1.55em] (x) at ($(m.east-|r)!2/3!(m.north east-|r)$) {};
		\draw[black, wav, shift={(x.center)}]
		plot[domain=-2.2:2.2, samples=120, smooth]
		(\x, {0.6*exp(-0.45*\x*\x)*sin(900*\x)});
		\node[above=-0.18em, text depth=0] at (x.north) {Input};
		\draw[->] (x.east) -- (x.east -| m.west);

		\node[minimum width=4.4em, wavScale, minimum height=1.55em] (e) at ($(m.east-|r)!2/3!(m.south east-|r)$) {};
		\draw[gray, wav, shift={(e.center)}]
		plot[domain=-2.2:2.2, samples=120, smooth]
		(\x, {0.6*exp(-0.3*\x*\x)*sin(600*\x)*cos(250*\x)});
		\node[below=-0.18em, text=gray] at (e.south) {Enrollment};
		\draw[->, mydashed, draw=gray] (e.east) -- (e.east -| m.west); 

		\coordinate[right=1.15em of m] (split);
		\draw (m.east) --  (split) node[above left] {$\hat{\s}$};

		\node[loss, right=1.2em of split, yshift=-1.8em, draw=lossgreen, line width=0.11em, minimum height=2.35em] (mos) {$-\frac{1}{K} \sum_{k=1}^K \lambda_k \mathrm{MOS}_k(\hat{\s})$};
		\path let \p1 = ($(mos.east) - (mos.west)$) in
			node[loss, right=1.2em of split, yshift=1.8em, minimum width=\x1 - 0.08em] (stft) {$D(\s, \hat{\s})$};
		\draw[->] (split) |- (stft.west);
		\draw[->] (split) |- (mos.west);
		\fill (split) circle (0.15em);

		\draw[->] (r.east) -| ([xshift=2em]stft.north);

		\node[anchor=south west, inner sep=0.2em] at (stft.north west) {\textit{Predictive}};
		\node[anchor=south west, inner sep=0.2em, text depth=0] at (mos.north west) {\textit{Perceptual Quality}};

		\node[circle, draw, minimum size=1.05em, inner sep=0pt, font=\bfseries]
			(lsum) at ([xshift=0.8em]stft.east |- split) {$+$};
		\draw[->] (stft.east) -| (lsum.north);
		\draw[->] (mos.east) -| (lsum.south);

		\draw[grad] (lsum.east) -- ++(0.8,0) |- ($(mos.south) + (0,-0.6)$) -| (m.south);

	\end{scope}
	
	\coordinate (separator) at ($(titleFine.north) + (0, 0.3em)$);
	\draw[overlay, gray!60, line width=0.045em, mydashed]
		(current bounding box.west |- separator) --
		(current bounding box.east |- separator);
\end{tikzpicture}
    \caption{Overview of the examined predicted MOS optimization methods: adversarial attack and MOS-aware fine-tuning.}
    \label{fig:finetuning_diagram}
\end{figure}
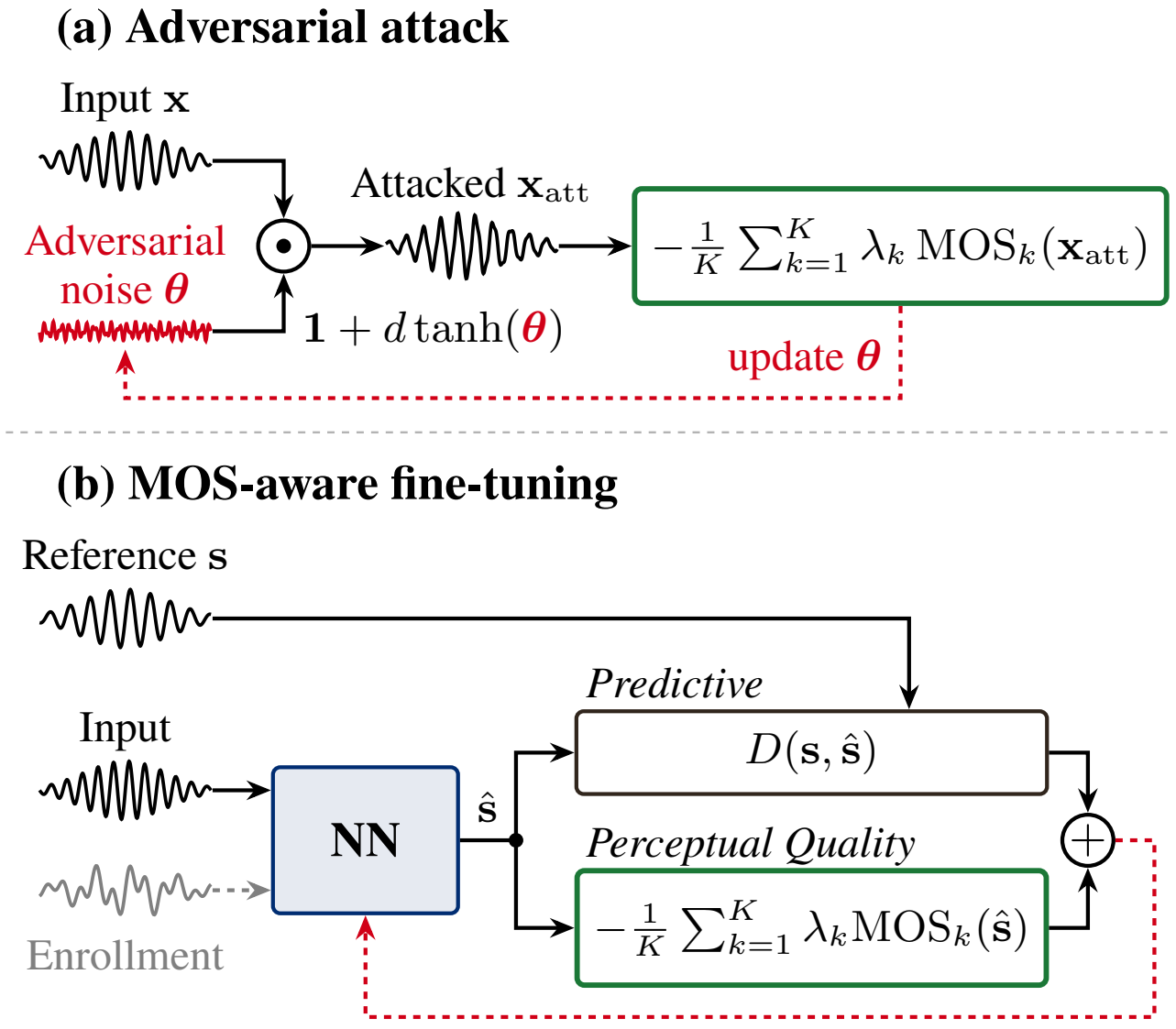

\subsection{Adversarial Attack}

Let $\x \in \RR^T$ be an audio signal of length $T$, and let
$\mathrm{MOS}_k$ denote the $k$-th MOS predictor, with
$k \in \{1, \ldots, K\}$.
To investigate the vulnerability of MOS predictors, we aim to find an imperceptible perturbation $\bdelta \in \RR^T$ such that the perturbed signal $\x_\mathrm{att} = \x + \bdelta$ maximizes one or more predicted MOS values simultaneously using the following objective:
\begin{equation}
    \label{eq:general_attack_optimization_formulation}
    \mathcal{L}_{\mathrm{att}} = -\frac{1}{K}\sum_{k=1}^{K} \lambda_k  \operatorname{MOS}_k(\x + \bdelta)
\end{equation}
where $\lambda_k$ is the loss weight for the $k$-th MOS predictor.

However, direct optimization of $\bdelta$ can lead to perceptible perturbations of the input audio signal.
To mitigate this issue, \cite{lin2023robustness} defined the perturbation as $\bdelta_{\mathrm{att}}^{\mathrm{Lin}} = d \tanh (\btheta)$, where $d > 0$ is a small constant controlling the maximum perturbation amplitude and $\btheta \in \RR^T$ is learned with time-frequency regularization. 

However, doing so does not guarantee imperceptibility, particularly in low-energy or silent regions where the local SNR can be low.
Similar to~\cite{lo2021_multiplicative_av_attack}, we instead define the perturbation as:
\begin{align}
    \bdelta &= d (\x \odot \tanh(\btheta)),
\end{align}

where $\odot$ represents element-wise multiplication, and $d$ controls the perturbation amplitude relative to the input signal, as can be seen from the equivalent formulation:
\begin{align}
    \x_{\mathrm{att}} &= \x + \bdelta =  \x \odot (\boldsymbol{1} + d\tanh(\btheta)),
\end{align}
where $\boldsymbol{1} \in \RR^T$ is a vector of ones.
Unlike the additive perturbation of~\cite{lin2023robustness},
our formulation guarantees a lower bound on the local SNR
at every nonzero sample $t$, which also implies a lower bound
on the global SNR:

\begin{align}
    \mathrm{SNR}(\x, \x_{\mathrm{att}})
    \geq
    \min_{\substack{1 \leq t \leq T\\x[t] \neq 0}}
    \mathrm{SNR}(x[t], x_{\mathrm{att}}[t])
    \geq
    -20 \log_{10}(d).
\end{align}

\subsection{Adversarial Attack Algorithm}

Algorithm~\ref{alg:attack} presents the adversarial attack optimization, while the conceptual overview is displayed in \cref{fig:finetuning_diagram_attack}.
We initialize $\btheta$ to zero and iteratively update it using the AdamW optimizer~\cite{loshchilov2018decoupled} to maximize the predicted MOS values of the perturbed signal $\x_\mathrm{att}$.

\begin{algorithm}[H]
        \caption{Adversarial attack algorithm.}
        \label{alg:attack}
        \begin{algorithmic}[1]
            \State Initialize $\btheta \gets \mathbf{0}$
    
            \For{$n \gets 1 \text{ to } N$}
    
                \State $\mathbf{x}_\mathrm{att} \gets \x \odot (\boldsymbol{1} + d \tanh(\btheta))$ 
    
                \State $\mathcal{L}_{\mathrm{att}} \gets
                    - \frac{1}{K}\sum_{k=1}^K \lambda_k \operatorname{MOS}_k(\mathbf{x_\mathrm{att}})$
                \vspace{0.2em}
                \State Update $\btheta$ using
                    $\nabla_{\btheta}\mathcal{L}_{\mathrm{att}}$
                    and $\mathrm{AdamW}$
            \EndFor
    
            \State \Return $\mathbf{x}_\mathrm{att}$

        \end{algorithmic}
    \end{algorithm}

\subsection{MOS-aware fine-tuning}
To analyze the use of MOS predictors as an auxiliary loss function during training of speech processing models, we use the REAL-TSE challenge~\cite{wang2026slt} setup as an example, in which the goal is to perform TSE on real recordings. We initialize our model from a checkpoint provided by the challenge winners~\cite{klement2026realtse_report}, and fine-tune it as shown in~\cref{fig:finetuning_diagram_training}.

We directly optimize the predicted MOS, following~\cite{universa}, using a composite loss that combines predictive and perceptual quality losses, defined for reference $\s$ and estimate $\hat{\s}$ as follows:
\begin{align}
    \mathcal{L}\!=\!\big\lVert \lvert \mathrm{STFT}(\s) \rvert \!-\! \lvert \mathrm{STFT}(\hat{\s}) \rvert \big\rVert_1 \!-\! \frac{1}{K} \sum_{k=1}^K \lambda_k\mathrm{MOS}_k(\hat{\s}),
\end{align}
where $K$ is the number of MOS predictors included in the objective and STFT denotes the short-time Fourier transform. The first term is the predictive loss, denoted by $D(\s,\hat{\s})$ in \cref{fig:finetuning_diagram_training}. Following the prior work of~\cite{klement2026realtse_report}, we use magnitude-only STFT instead of complex STFT due to training against pseudo-targets created from the close-talk microphones.
Our preliminary experiments showed that adjusting individual MOS predictor weights was not necessary to observe improvements on all the optimized MOS values during fine-tuning. Therefore, the weights $\lambda_k$ are here all taken to be equal to an overall MOS loss weight $\lambda$.

\section{Overview of MOS Predictors}
In this work, we explore nine commonly used MOS predictors: DNSMOS (OVRL, P.835)~\cite{reddy2022dnsmos}, three different DNSMOS Pro~\cite{cumlin2024dnsmos_pro} checkpoints denoted as Pro BVCC, Pro NISQA, and Pro VCC2018, DistillMOS~\cite{stahl2025distillation}, NISQA~\cite{mittag_nisqa}, SCOREQ~\cite{ragano2024scoreq}, UrgentMOS~\cite{wang2026urgentmos}, and UTMOS~\cite{saeki_utmos}. These MOS predictors are based on a variety of architectures and SSL backbones trained on different data using various loss functions and training targets. Below, we describe the architecture and training similarities and differences, which we will later use in our analyses.

\subsection{Training Data and Targets}
\Cref{tab:mos_training_data_and_feat_extractor} provides an overview of the MOS predictor training datasets, including DNS Challenge~\cite{dns_challenge}, VCC2018~\cite{vcc2018}, BVCC~\cite{bvcc,mos_challenge}, NISQA-SIM and NISQA-LIVE~\cite{mittag_nisqa}, PSTN~\cite{pstn}, and Tencent~\cite{conferencingspeech2022}.

DNSMOS and Pro VCC2018 were trained on datasets not used by any other MOS predictor, whereas Pro BVCC and UTMOS shared the same training data, as did Pro NISQA and SCOREQ. The remaining MOS predictors exhibit partial overlap in their training data, either directly or through distillation. Furthermore, UrgentMOS was trained to also predict the scores of DistillMOS, NISQA, SCOREQ, and UTMOS.

\subsection{Model Architectures}
The bottom part of~\cref{tab:mos_training_data_and_feat_extractor} provides an overview of the feature extractors. All convolutional neural network (CNN)-based predictors were trained from scratch. On top of the CNN, DNSMOS and DNSMOS Pro stack a simple 3-layer multilayer perceptron (MLP), while DistillMOS and NISQA both stack a transformer. Furthermore, the last three MOS predictors are based on SSL feature extractors. SCOREQ and UTMOS both utilize the same wav2vec 2.0 Base~\cite{wav2vec2} checkpoint and perform joint fine-tuning of the MOS predictor head and the SSL backbone. On the other hand, UrgentMOS uses the WavLM Base+ checkpoint~\cite{wavlm} and keeps it frozen during the entire course of training.

\begin{table}[t]
    \centering

    \setlength{\aboverulesep}{0pt}
    \setlength{\belowrulesep}{0pt}
    \renewcommand{\arraystretch}{1.2}
    \newcommand{\rotlabel}[1]{\rotatebox{90}{\hspace{3pt}#1\hspace{4pt}}}
    \newcommand{\gridrule}{\noalign{{\color{black!20}\hrule height 0.4pt}}}
    \footnotesize
    \begin{tabular}{@{}l|*{8}{c!{\color{black!20}\vrule}}c@{}}
        \toprule
        Dataset & \rotlabel{DNSMOS} & \rotlabel{Pro BVCC} & \rotlabel{Pro NISQA} & \rotlabel{Pro VCC2018} & \rotlabel{DistillMOS} & \rotlabel{NISQA} & \rotlabel{SCOREQ} & \rotlabel{UrgentMOS} & \rotlabel{UTMOS} \\
        \midrule
        DNS Challenge  & \cmark &        &        &        &        &        &        &        &        \\
        \gridrule
        VCC2018        &        &        &        & \cmark &        &        &        &        &        \\
        \gridrule
        BVCC           &        & \cmark &        &        & \omark &        &        &        & \cmark \\
        \gridrule
        NISQA-SIM      &        &        & \cmark &        & \omark & \cmark & \cmark & \cmark &        \\
        \gridrule
        NISQA-LIVE     &        &        &        &        & \omark & \cmark &        & \cmark &        \\
        \gridrule
        PSTN           &        &        &        &        & \omark &        &        & \cmark &        \\
        \gridrule
        Tencent        &        &        &        &        & \omark &        &        & \cmark &        \\
        \midrule
        Other datasets &        &        &        &        & \fmark & \fmark &        & \fmark &        \\
        \bottomrule
        \addlinespace[6pt]
        \toprule
        Feature extractor &     &        &        &        &        &        &        &        &        \\
        \midrule
        CNN            & \ding{117} & \ding{117} & \ding{117} & \ding{117} & \ding{117} & \ding{117} &        &        &        \\
        \gridrule
        wav2vec 2.0 Base     &        &        &        &        &        &        & \cmark &        & \cmark \\
        \gridrule
        WavLM Base+          &        &        &        &        &        &        &        & \cmark &        \\
        \bottomrule
    \end{tabular}
    \caption{Training data (top) and feature extractor (bottom) of the nine MOS predictors. \cmark: trained on the dataset or uses the feature extractor, \omark: used only through distillation, i.e., the dataset was used to train the XLS-R-SQA teacher~\cite{tamm2023xlsr} whose scores DistillMOS learns, \fmark: further model-specific data that may not be shared with the other predictors, \ding{117}: model-specific CNN trained from scratch.}
    \label{tab:mos_training_data_and_feat_extractor}
\end{table}

\section{Experimental Setup}

\subsection{Data}
To evaluate the methods in various conditions, we used VoiceBank-DEMAND (VB-DMD)~\cite{botinhao2016investigating} noisy and clean test utterances for the adversarial attack, allowing us to directly compare how the presence of noise affects the attack.
We further used the EVAL-1 split of REAL-T~\cite{li2025realt,wang2026slt} (denoted REAL-T in all reported results), a real-world TSE benchmark comprising segments from AliMeeting~\cite{yu2022_alimeeting}, AMI~\cite{kraaij2005ami}, CHiME-6~\cite{watanabe2020_chime6}, and DiPCo~\cite{ban_Segbroeck2020_dipco}, which allowed us to evaluate the adversarial perturbations on real-world data. There, we processed the noisy mixtures with the TSE system described in~\cite{klement2026realtse_report} and attacked the extracted waveforms instead of the input noisy mixtures.

For the MOS-aware fine-tuning, we followed the training setup from a REAL-TSE submission~\cite{klement2026realtse_report}.
In particular, the fine-tuning was applied to the fourth training stage on AISHELL-4~\cite{fu2021_aishell4}, AISHELL-5~\cite{dai2025_aishell5}, AMI, CHiME-6, and DiPCo with pseudo-targets obtained from the close-talk microphones.
Furthermore, we utilized Libri2Mix~\cite{cosentino2020librimix} with randomly-selected enrollments from the same speaker (fixed throughout the experiments) to examine the fine-tuning performance on significantly easier synthetic data.

\subsection{Adversarial Attack Details}
We attack each waveform separately.
To ensure local SNR above 40~dB, we set $d=0.01$. The number of optimization iterations was $N=2000$ with learning rate (LR) $\alpha=0.005$.
To balance the joint optimization of $K=9$ MOS predictors, we set the loss weights for SCOREQ, UrgentMOS, and UTMOS to $20$ (gradients being dominated by the other MOS predictors), while setting the rest of the weights to $1$.

\subsection{MOS-aware Fine-tuning Details}
We initialize the TSE model from a REAL-TSE submission checkpoint that was not trained with any MOS-aware loss~\cite[Table I last row]{klement2026realtse_report}.
The model was fine-tuned for an additional 100k steps with linear LR warmup for 2k steps and peak LR set to $0.0001$, followed by cosine LR decay.
The fine-tuning procedure was the same for REAL-T and Libri2Mix.

We fine-tune the TSE model in two regimes: UTMOS-only fine-tuning, which includes only UTMOS in the MOS loss, and five-predictor fine-tuning, which includes DNSMOS, NISQA, SCOREQ, UrgentMOS, and UTMOS. Due to computational constraints, we selected the five common MOS predictors and dropped DNSMOS Pro and DistillMOS.
Values of $0.01$, $0.1$, and $1.0$ were investigated for the overall MOS loss weight $\lambda$.

We define the baseline as the TSE model fine-tuned without the auxiliary MOS loss ($\lambda=0$) for the same number of training steps, to eliminate the effect of possible improvement from further fine-tuning. We refer to the models fine-tuned with $\lambda>0$ as MOS-fine-tuned models.

\subsection{Metrics}
Apart from the selected MOS predictors, we follow the REAL-TSE challenge setup~\cite{wang2026slt} and calculate WER using the same speech recognition model, Zipformer~\cite{yao2024zipformer}.
Furthermore, we utilize wideband PESQ~\cite{rix2001pesq} to evaluate the extracted waveform against the clean target-speaker reference on Libri2Mix.

\subsection{Human Listening Test}

Unlike the adversarial attack, which is designed to be imperceptible, MOS-aware fine-tuning is unconstrained and may affect the perceptual quality of the TSE output. To assess these effects, we conduct a comparison category rating (CCR) listening test following ITU-T P.808~\cite{itutp808}, using an open-source toolkit~\cite{naderi2020p808toolkit}. In this A/B test, listeners are presented with two audio clips in randomized order and rate their relative quality on a scale from $-3$ (the first clip is much better) to $3$ (the second clip is much better).

We compare the outputs of the MOS-fine-tuned models against the baseline.
Since MOS-aware fine-tuning may also change the extracted speaker, we filter out utterances with potential speaker mismatches to focus the evaluation on perceptual quality differences.
For Libri2Mix, we exclude utterances with baseline WER above 20\% and randomly select 40 utterances.
For REAL-T, we first restrict the utterance duration to 7--15 s.
Due to the difficulty of REAL-T, baseline WER thresholding alone could discard valid comparisons where both models extract the same speaker despite high WER.
Instead, we obtain VAD outputs using FireRedVAD~\cite{xu2026fireredasr2s} for the baseline and all MOS-fine-tuned models.
For each utterance, we compute the VAD F1 score between the baseline and each MOS-fine-tuned model and average these scores across the MOS-fine-tuned models.
We then exclude utterances with an average F1 score below 0.9 or baseline WER above 100\%.
This filtering retains approximately 87\% of the REAL-T utterances, from which we randomly select 40 utterances per English subset (AMI, CHiME-6, and DiPCo). We confirm no presence of speaker confusions after listening to the selected pairs.

In total, the listening test includes 160 utterances: 120 from REAL-T and 40 from Libri2Mix. Each comparison is rated by six different listeners.

\section{Test-time Adversarial Attack Results}

\begin{table}[tb]
    \centering
    \small
    \begin{tabular}{@{}lcccc@{}}
        \toprule
        & \multicolumn{2}{c}{Min.\ local SNR (dB)} & \multicolumn{2}{c}{PESQ} \\
        \cmidrule(lr){2-3} \cmidrule(lr){4-5}
        Dataset & Mean $\pm$ SD & Min & Mean $\pm$ SD & Min \\
        \midrule
        REAL-T       & $40.20 \pm 0.20$ & $40.02$ & $4.42 \pm 0.18$ & $3.50$ \\
        VB-DMD clean & $40.55 \pm 0.34$ & $40.07$ & $4.50 \pm 0.09$ & $2.53$ \\
        VB-DMD noisy & $40.51 \pm 0.37$ & $40.05$ & $4.59 \pm 0.05$ & $4.18$ \\
        \bottomrule
    \end{tabular}
    \caption{Imperceptibility of the attack: minimum local SNR and PESQ of the attacked signal with respect to the original, as mean $\pm$ standard deviation (SD) over files and the lowest value of any file.}
    \label{tab:attack_imperceptibility}
\end{table}
\subsection{Attack Imperceptibility}

\Cref{tab:attack_imperceptibility} confirms that minimum local SNR across all the utterances is above 40 dB, and 
further shows that average PESQ is above 4.4 for all datasets (maximum value of Python implementation of wideband PESQ is 4.64).
However, a few attacked utterances from VB-DMD clean and REAL-T after TSE had surprisingly low PESQ score.
We manually listened to the outliers and observed no perceptible difference between the original and the attacked signals.

\subsection{Single MOS Predictor Attack}

\begin{figure}[btp]
    \centering
    \subfloat{\label{fig:single_attack_heatmaps_stacked_vbdmd_clean}}%
    \subfloat{\label{fig:single_attack_heatmaps_stacked_vbdmd_noisy}}%
    \subfloat{\label{fig:single_attack_heatmaps_stacked_real_t}}%
    \resizebox{\linewidth}{!}{\input{figures/single_attack_heatmaps_stacked.tex}}
    
    \caption{Mean change in predicted MOS after single MOS predictor attacks on (a)~VB-DMD clean, (b)~VB-DMD noisy and (c)~REAL-T after TSE. Columns are the attacked MOS predictors and rows the evaluated MOS predictors. The diagonal shows the increase in each attacked predictor's own score. The \enquote{None} column on the left gives the mean predicted MOS of the original signals before the attack.}
    \label{fig:single_attack_heatmaps_stacked}
\end{figure}

Figure~\ref{fig:single_attack_heatmaps_stacked} shows attacked MOS predictors on the x-axis and evaluated MOS predictors on the y-axis.
Each attacked predictor's score increases substantially, with some even exceeding MOS maximum $5$.
The attack may also influence held-out MOS predictors, but the behavior is not consistent across datasets, except for SCOREQ and UTMOS, where attacking either predictor consistently increases the other's score.
Comparing their training data and feature extractors in \cref{tab:mos_training_data_and_feat_extractor} suggests that their initialization from the same pretrained SSL checkpoint, despite subsequent fine-tuning, may explain this behavior.
In contrast, the DNSMOS Pro variants share the same architecture but show little mutual attack transfer.
Similarly, Pro BVCC and UTMOS share training data without consistent attack transfer.
Furthermore, UrgentMOS, despite being trained to mimic multiple MOS predictors, exhibits limited attack transfer to the models it was trained to approximate (e.g., DistillMOS, SCOREQ, and UTMOS).
These observations suggest that shared SSL initialization may play a more important role in attack transfer than architectural or training-data similarities, which we investigate in the next section.

\subsection{Does Shared SSL Cause Attack Transfer?}
\label{sec:ssl_transfer}

Our previous results suggest that similarities in training data or architecture among MOS predictors trained from scratch, as well as MOS predictor distillation, do not necessarily lead to strong attack transfer. However, SCOREQ and UTMOS both rely on SSL features extracted from wav2vec 2.0 Base. To investigate whether sharing the same pretrained SSL checkpoint facilitates attack transfer and to isolate the contribution of the SSL backbone, we used the CAL-MOS~\cite{ferreira2026cal} training codebase\footnote{\href{https://github.com/Akcit-MOS-Prediction/CAL-MOS}{https://github.com/Akcit-MOS-Prediction/CAL-MOS}}, which employs a simple MLP on top of SSL features. We selected two SSL backbones: wav2vec 2.0 Base (used by SCOREQ and UTMOS) and WavLM Base+ (used by UrgentMOS). For each backbone, we trained two MOS predictors on the BVCC dataset, one with the SSL backbone frozen and the other with it fine-tuned. Among the nine MOS predictors in the main study, Pro BVCC and UTMOS were trained on BVCC. Finally, we attacked each predictor independently and evaluated the resulting signals to assess attack transfer.

\Cref{fig:ssl_transfer_summary} summarizes the main results.

First, attacking a predictor based on wav2vec~2.0 Base over-optimizes SCOREQ and UTMOS, which were initialized from the same pretrained SSL checkpoint, by up to 0.25 and 0.23 on REAL-T, while UrgentMOS gains at most 0.04. Conversely, attacking a predictor based on WavLM Base+ raises UrgentMOS by up to 0.30, but SCOREQ and UTMOS by at most 0.09.
The transfer occurs whether the attacked predictor's SSL backbone was frozen or fine-tuned, although the predictor with a fine-tuned WavLM Base+ backbone transfers less to UrgentMOS than the one with a frozen backbone, likely because UrgentMOS's SSL backbone was kept frozen.
In contrast, the six predictors without an SSL backbone all decrease by 0.01 to 0.08 on average, and none of them gains more than 0.09 under any of the four attacks, not even Pro BVCC, which was trained on the same data as our predictors.
Hence, in our experiments, attacks transferred most strongly to predictors initialized from the same pretrained SSL checkpoint, with weaker transfer between different SSL backbones and minimal transfer to predictors without SSL features. These findings suggest that future MOS predictors initialized from the same pretrained SSL checkpoint may also be susceptible to attack transfer.

\begin{figure}[!htbp]
    \centering
    \subfloat{\label{fig:ssl_transfer_summary_vbdmd_clean}}%
    \subfloat{\label{fig:ssl_transfer_summary_vbdmd_noisy}}%
    \subfloat{\label{fig:ssl_transfer_summary_real_t}}%
    
    \resizebox{0.92\linewidth}{!}{\input{figures/ssl_transfer_summary.tex}}
    
    \caption{Mean change in predicted MOS after attacking our BVCC-trained predictors built on wav2vec~2.0 Base or WavLM Base+, with the SSL backbone frozen or fine-tuned during predictor training, on (a)~VB-DMD clean, (b)~VB-DMD noisy and (c)~REAL-T after TSE. As none of the six MOS predictors without SSL backbones exhibit substantial attack transfer, we show only their mean.}
    \label{fig:ssl_transfer_summary}
\end{figure}

\subsection{Joint Attack on All Nine MOS Predictors}

\begin{figure}[!htbp]
    \centering
    \subfloat{\label{fig:joint_attack_spider_real_t}}%
    \subfloat{\label{fig:joint_attack_spider_vbdmd_noisy}}%
    \subfloat{\label{fig:joint_attack_spider_vbdmd_clean}}%
    \input{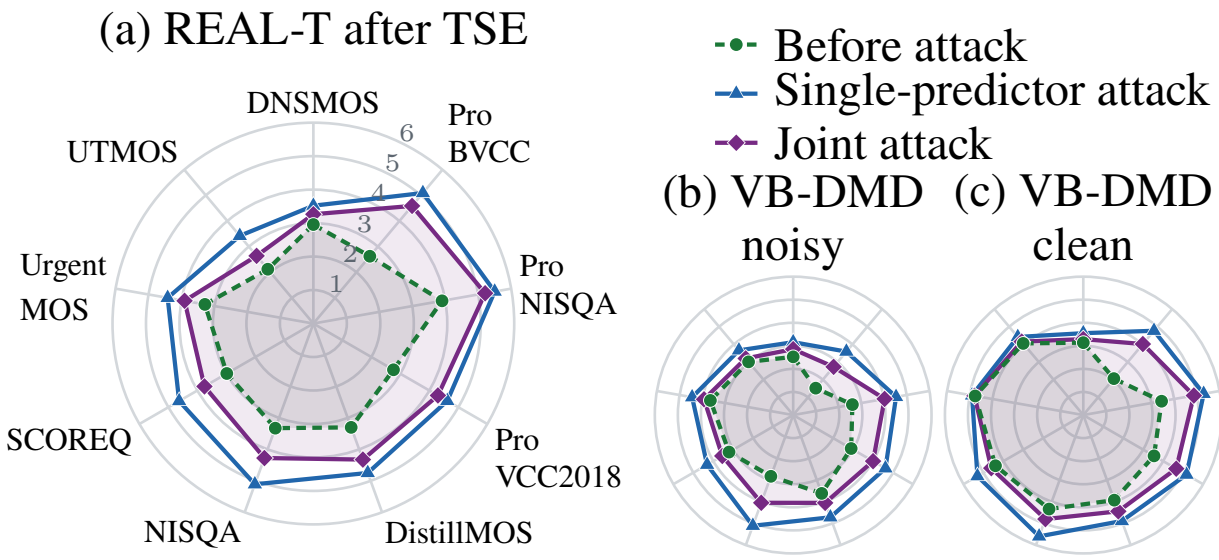}
    \caption{%
    MOS predicted by the nine predictors before attack (dashed green), after single-predictor attacks (blue triangles, using a separate perturbation for each predictor), and after the joint attack on all nine predictors with a single perturbation (purple diamonds), for REAL-T after TSE, VB-DMD noisy, and VB-DMD clean.%
    }
    \label{fig:joint_attack_spider}
\end{figure}

We next investigate a joint attack, which optimizes all nine MOS predictors simultaneously using a single perturbation per utterance.
\Cref{fig:joint_attack_spider} shows the predicted MOS before attack, after single-predictor attacks (one separate perturbation per predictor), and after the joint attack.
The joint attack increases all nine scores across datasets while maintaining the same perturbation constraints as the single-predictor attacks.
Although the gains are generally smaller than those achieved by attacking each predictor individually, they remain consistent across datasets.
This demonstrates that, despite differences in model architectures and training procedures, a single perturbation per utterance can increase the scores of all nine predictors.
Consequently, using multiple MOS predictors for evaluation does not necessarily prevent metric over-optimization.

\subsection{Adversarial Attack vs. Input SNR}
\begin{figure}[!htbp]
    \centering
    \input{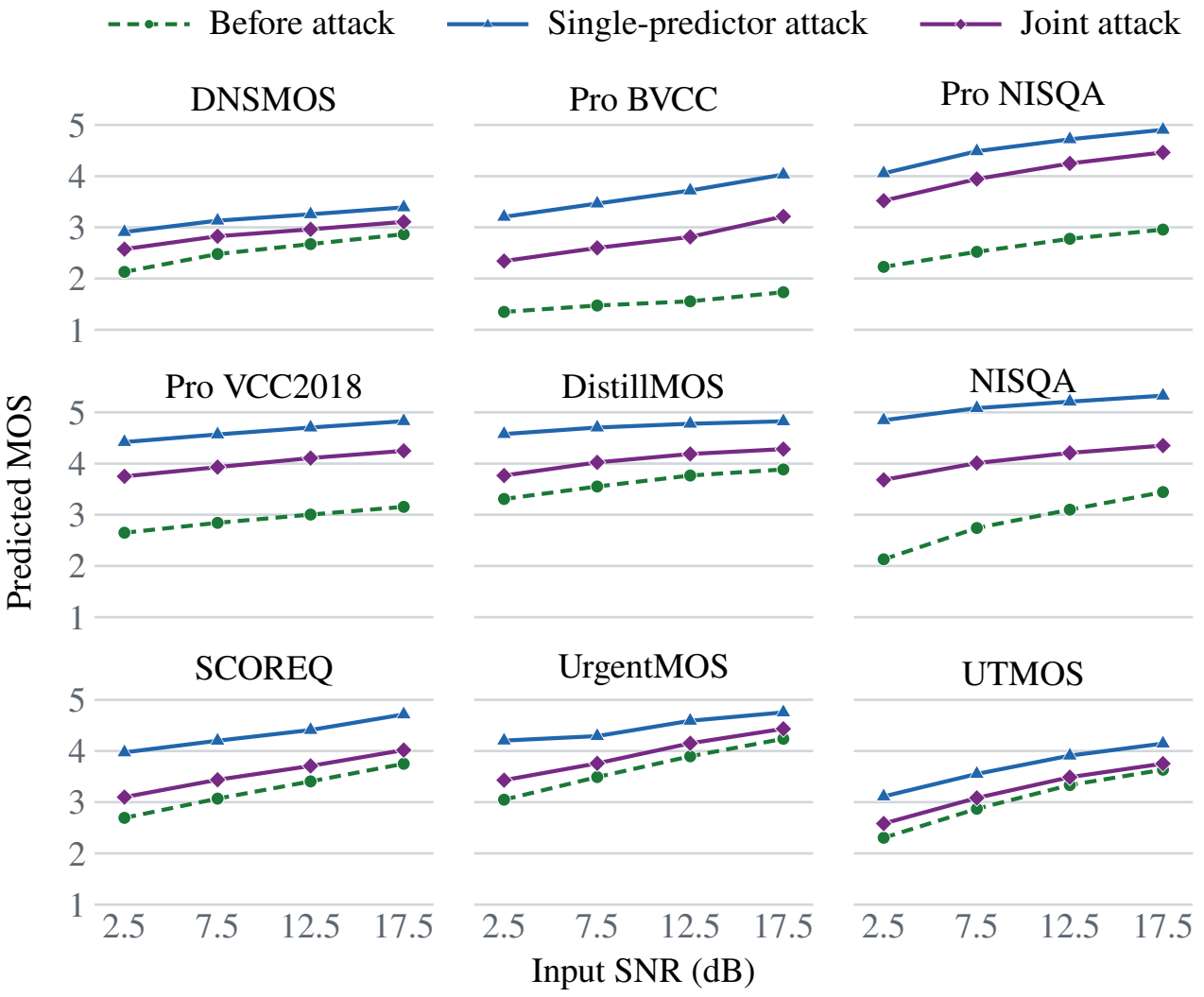}
    \caption{Mean predicted MOS on VB-DMD noisy per input SNR, before the attack, after the single-predictor attack on the shown predictor, and after the joint attack on all nine predictors.}
    \label{fig:vbdmd_noisy_snr}
\end{figure}

Lastly, we revisit the attack results on noisy recordings to investigate how metric over-optimization depends on the input SNR. \Cref{fig:vbdmd_noisy_snr} shows the results from \cref{fig:joint_attack_spider_vbdmd_noisy} split into the SNR groups of VB-DMD.
We observe increases in predicted MOS across all SNR groups, showing that MOS predictors can be over-optimized regardless of the amount of noise in the input.
These results suggest that increasing predicted MOS does not necessarily guide optimization toward perceptually cleaner speech, even when the input contains substantial environmental noise.

\section{MOS-aware Fine-tuning Results}
\begin{figure}[!htbp]
    \centering
    \resizebox{\linewidth}{!}{\input{figures/finetuning_table_stacked.tex}}
    \caption{Evaluation of MOS-aware fine-tuning on (a)~REAL-T and (b)~Libri2Mix with the UTMOS-only and five-predictor objectives at three MOS loss weights: baseline values (``None'') and changes from the baseline (WER in percentage points; PESQ for Libri2Mix only). Below each table, the ITU-T P.808 CCR listening test of each MOS-fine-tuned model against the baseline is shown: 95\% bootstrap confidence interval (CI) and the rating mean, shown as a zoom into the range around 0 of the full CCR rating scale ($-3$ to $+3$, left).}
    \label{fig:finetuning_results_stacked}
\end{figure}

Unlike the joint attack, which is designed to preserve perceptual quality, MOS-aware fine-tuning does not impose such a constraint. We therefore examine whether the resulting improvements in predicted MOS correspond to changes in human-perceived quality. The fine-tuning results are shown in \cref{fig:finetuning_results_stacked}. All metrics are evaluated on the same subsets of utterances used in the listening test, allowing direct comparisons across fine-tuning settings and with human ratings.

MOS-aware fine-tuning increases all optimized MOS values on both datasets across all tested loss weights, mirroring the adversarial attack results. Notably, optimizing UTMOS alone also generally increases the scores of the four held-out MOS predictors, while five-predictor fine-tuning increases all five scores simultaneously. However, unlike the adversarial attacks, higher MOS loss weights tend to degrade intelligibility. On REAL-T, WER increases substantially at higher weights due to babbling-like artifacts that contribute to reduced intelligibility, particularly on challenging real-world recordings. A similar trend is observed on Libri2Mix, where WER increases and PESQ generally decreases with increasing MOS loss weight.

The bottom panels of \cref{fig:finetuning_results_stacked} show the human listening results. We compute 95\% confidence intervals using a two-way cluster bootstrap with 5000 resamples over listeners and comparison pairs.\footnote{Two-way cluster bootstrapping accounts for within-rater and within-clip dependencies.} On REAL-T, the mean CCR ratings remain close to zero across all fine-tuning settings, with confidence intervals including zero despite substantial improvements in predicted MOS. 
On Libri2Mix, only UTMOS-only fine-tuning with a MOS loss weight of $1.0$ yields a statistically significant perceptual improvement, although the mean CCR rating remains close to zero. In contrast, five-predictor fine-tuning does not yield a statistically significant perceptual improvement on either dataset, despite consistently increasing all five predicted MOS values.

These findings demonstrate that improvements in predicted MOS, even when observed across multiple held-out MOS predictors or achieved by jointly optimizing multiple predictors, do not necessarily translate into better human-perceived speech quality. This highlights the limitations of relying on held-out MOS predictors to evaluate MOS-optimized systems and reinforces the importance of human listening tests.

\section{Conclusion}
In this work, we demonstrated that test-time adversarial perturbations constrained to a minimum local SNR of 40~dB could increase the predicted scores of nine MOS predictors, both individually and simultaneously, even in noisy speech. More importantly, we observed that attacking an SSL-based MOS predictor can also overoptimize a held-out predictor based on the same pretrained SSL checkpoint, raising concerns about the reliability of such predictors as independent evaluation metrics.

During MOS-aware fine-tuning, higher MOS loss weights generally increased WER and decreased PESQ. Meanwhile, both optimized and held-out MOS predictors reported higher scores without consistent gains in human listening tests. Jointly optimizing five predictors likewise raised all five predicted scores without statistically significant perceptual improvements. These findings demonstrate that higher predicted MOS scores, whether reported by held-out predictors or achieved through joint optimization of multiple predictors, do not necessarily reflect better perceived speech quality, reinforcing the importance of human listening tests when evaluating MOS-optimized systems.

\bibliography{references}


\end{document}